\documentclass{iau}

\usepackage{amsmath}
\usepackage{graphicx}
\usepackage{multirow}

\usepackage{quoting}
\usepackage{natbib}
\def\aj{AJ}

\def\apj{ApJ}

\def\apjs{ApJS}

\def\aap{A\&A}

\def\aaps{A\&AS}
\def\mnras{MNRAS}
\def\pasp{PASP}

\def\rmxaa{Revista Mexicana de Astronomia y Astrofisica}

\begin{document}

\lefttitle{Paula Coelho}
\righttitle{Stellar Spectral Libraries}

\jnlPage{383}{395}
\jnlDoiYr{2026}
\doival{10.1017/S1743921325000766}
\volno{395}
\pubYr{2026}
\journaltitle{Stellar populations in the Milky Way and beyond}

\aopheadtitle{Proceedings IAU Symposium}
\editors{J. Mel\'endez,  C. Chiappini, R. Schiavon \& M. Trevisan, eds.}

\title{Stellar Spectral Libraries \\ for Stellar Population Studies}

\author{Paula R. T. Coelho}
\affiliation{Universidade de São Paulo}

\begin{abstract}
This talk presents a systematic review of stellar spectral libraries (SSLs) and their evolution in astronomical research, with a focus on their role in stellar population studies. Through a literature search covering publications from 1899 to 2024, we trace the development of SSLs from early photographic surveys to modern high-resolution digital collections. We examine the current state-of-the-art in both observational and synthetic libraries, discussing their relative strengths and impacts on the field. The review highlights how technological advances expand the capabilities of libraries, and it discusses future perspectives with upcoming facilities and the challenges of managing increasingly large datasets.
\end{abstract}


\maketitle

\begingroup
\renewcommand\thefootnote{}
\footnotetext{\noindent\emph{Accepted Manuscript.} This article has been published in a revised form in \emph{Proceedings of the International Astronomical Union}, Volume~20, Symposium S395 (2026), pp.~383--395, \url{https://doi.org/10.1017/S1743921325000766}. It has been accepted for publication and appears in the journal in a revised form, subject to peer review and/or input from the journal's editor. This version is free to view and download for private research and study only; not for re-distribution, re-sale or use in derivative works. \copyright~The Author(s), 2026. Published by Cambridge University Press on behalf of The International Astronomical Union.}
\addtocounter{footnote}{-1}
\endgroup

\section{Why do we care for Stellar Spectral Libraries?}

A Stellar Spectral Library (SSL) is a collection of stellar spectra which has been organised in a systematic manner.  Such a collection ideally has well-defined instrumental  parameters  (e.g. resolving power and wavelength coverage)  
and each spectrum is classified according to its atmospheric parameters (e.g., the spectral type in the simplest case or temperature, surface gravity, and chemical abundances in modern libraries).

These collections can be primarily classified as
empirical -- a collection of observed spectra -- or
theoretical (or synthetic) -- a collection of simulated spectra based on model atmospheres and radiative transfer codes, although hybrid collections are also possible.

\begin{figure}[t]
  \includegraphics[width=0.9\textwidth]{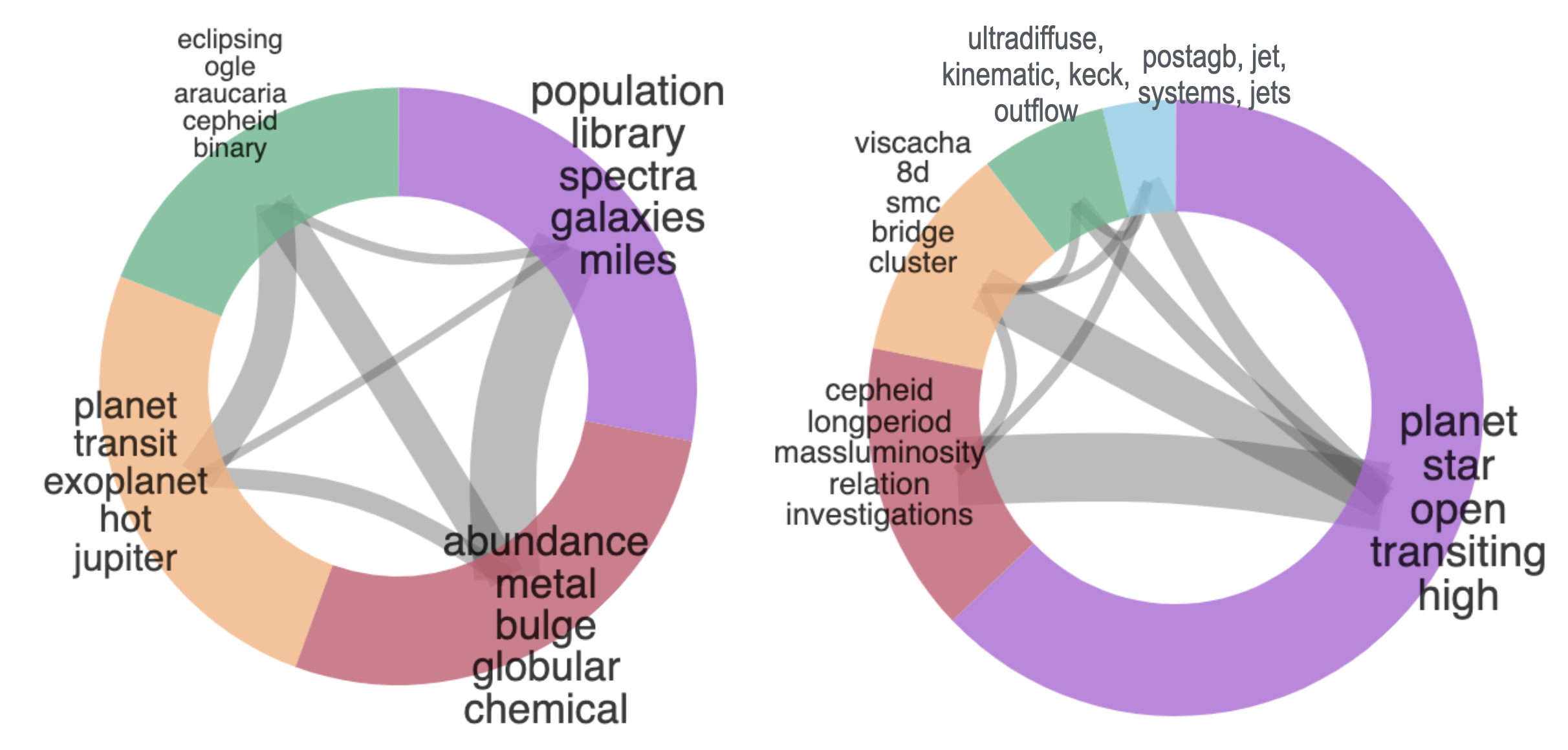}
  \caption{ADS paper networks built based on citations to \citet{coelho+05, coelho14}.}
  \label{fig-slide3}
\end{figure}

When I started working on this talk, I wanted to collect all the possible applications of SSLs, a task which turned out to be more difficult than I anticipated. 
I used the `Paper Network' algorithm provided by the \href{https://ui.adsabs.harvard.edu/}{Astrophysics Data System (ADS)}  to inspect how a few of my libraries have been used (figure \ref{fig-slide3}). I could identify the keywords I expected in 
resolved (abundance, metal, bulge, globular, chemical) and 
unresolved (population, library, spectra, galaxies) stellar populations studies, but many more came up, referring to studies on
exoplanets, transits,
variable stars, eclipsing binaries,
calibration of photometric surveys,
cosmic distance scale,
jets and mass accretion in post-AGB systems,
kinematics in ultra-diffuse galaxies,
outflows in AGNs... This literature network revealed that applications of SSLs are diverse and transversal to various fields of Astronomy. Yet, in the context of this conference, let's focus on the use of libraries as a key ingredient in stellar population models.

\begin{figure}[t]
  \includegraphics[width=0.9\textwidth]{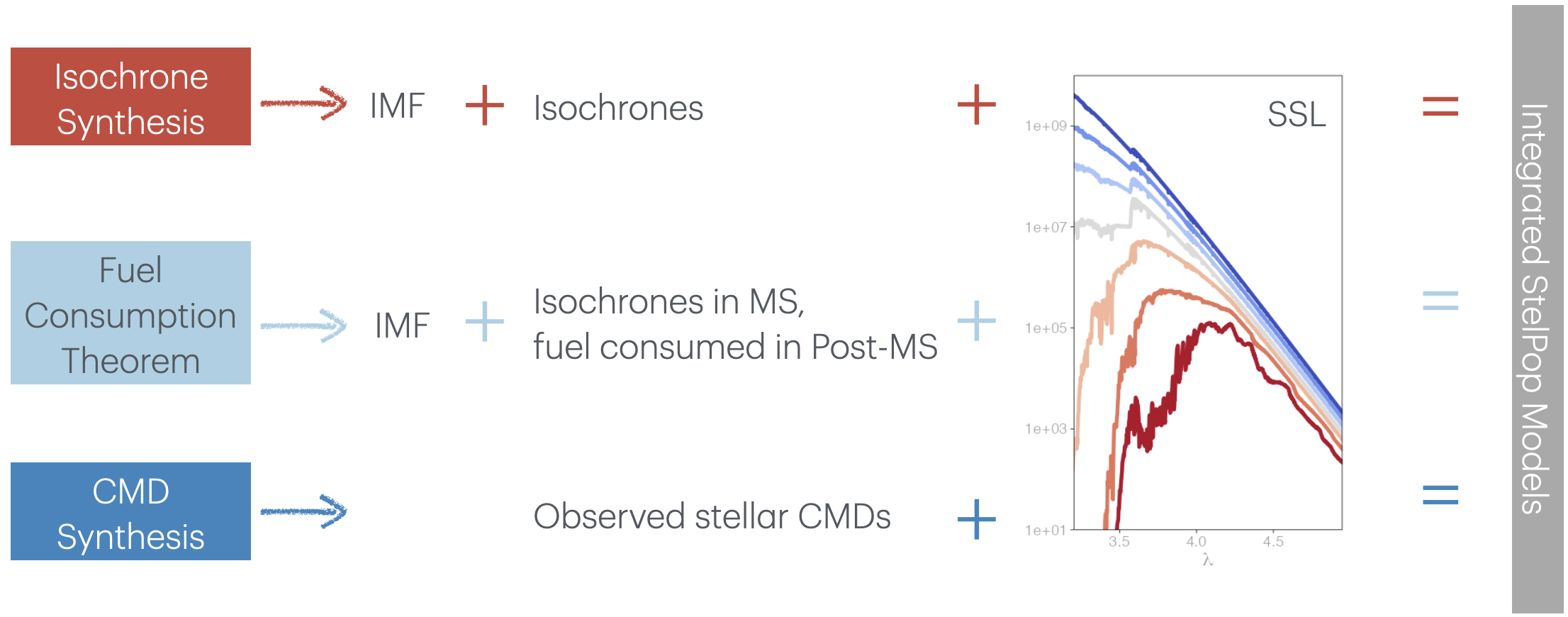}
  \caption{Schematics ingredients of three strategies to build simple stellar population models. See text for references.}
  \label{fig-slide4}
\end{figure}

The SSL is the layer of observability in stellar population models. This layer connects our model predictions to `something' that we can observe, i.e., light. Figure \ref{fig-slide4} illustrates schematically the ingredients of three strategies to build integrated-light stellar population models. In the isochrone synthesis method \citep[e.g.][]{CB91}, we start from an assumption for the initial mass function, models of stellar evolution represented by isochrones, and our layer of observability, the SSL. Another method is the fuel-consumption theorem \citep[e.g.][]{renzini_buzzoni86}, which replaces the post-main sequence phases of the isochrones with the fuel consumed by the star. The SSL is there. A third strategy ditches the choice of initial mass function and stellar models altogether; it uses high-quality observations of colour-magnitude diagrams of stellar clusters to know the locus and number of stars in each cell of a Kiel diagram \citep[e.g.][]{martins+19}. The SSL layer is still there.

\section{\label{sec-past}The Past}
Given the omnipresence of SSLs in modelling stellar populations, we can ask,  how did they evolve?

\subsection{A systematic review of literature}

I did a systematic review of the literature following the guidelines from \cite{kitchenham_charters07}. The literature database from the ADS was searched with the following query:

\begin{verbatim}
title:(("stellar" OR "stars" OR "standard" OR "standards") 
  AND  ("spectral" OR "spectra" OR "spectrophotometric" OR "synthesis")
  AND  ("library" OR "libraries" OR "atlas" OR "database" OR "grid"))
\end{verbatim}

The inclusion criteria were:

\begin{itemize}
\item the article is listed in the collection ``Astronomy'';
\item the article is refereed, and;
\item the full text is available in ADS.
\end{itemize}

\vspace{11pt}
The exclusion criteria were:
\begin{itemize}
\item the article describes codes instead of presenting an SSL;
\item the article is about SSP models, isochrones or equivalent;
\item the article is about an application of an SSL or its characterisation (e.g. derivation of atmospheric parameters); 
\item the library presented is about spectra of galaxies, and;
\item the library presented is relative to only one star (e.g. Sun, Arcturus, VV Cephei star KQ Puppis, P Cygni)
\end{itemize}

\vspace{11pt}
This search returned about 190 references, and additional entries were included from the ADS Citation Helper algorithm, the list maintained by David Montes (priv. comm.), references gathered by the 
\href{http://svo2.cab.inta-csic.es/theory/libtest/}{Spanish VO},
and a few references which were quoted in the SSL articles but had not shown in the ADS search. In total, 211 articles were gathered, published from 1899 to now. This list is publicly available as an 
ADS library\footnote{\url{https://scixplorer.org/public-libraries/-4DbD7e6Tw2WRz__tOPYIw}} and will continue to be updated on a best-effort basis.

Most libraries in the list targeted general-purpose applications and provided a wide range of stellar types (41\%), followed by warm ($\sim$ FGK) stars (14\%), hot stars (10\%) and cool stars (6\%). Other, more specific types of stars are covered, such as Wolf-Rayet stars, Young Stellar Objects, Brown dwarfs, Carbon stars, and White-dwarfs, among others.

\subsection{A Historical Mention}
The first libraries available in the ADS database are reviews of libraries, which at the time were published as books. In \citet{1899MNRAS..59..217}, the Royal Society presented a Gold Medal to Mr. Frank McClean, for his photographic survey of star spectra in both hemispheres.

The following year, the \citet{1900MNRAS..60..392} reviews a book by Sir William and Lady Huggins in a charming manner:

\begin{quoting}
``In the striking volume which has just appeared, published in such tasteful form as to recall some ancient volume rather than a modern scientific work, Sir William and Lady Huggins set forth an account of pioneering research in astrophysics. The volume contains a remarkable series of plates reproduced from photographs of stellar spectra between the wavelengths 4870 and 3300 [...] the plates are accompanied by 165 pages of text, which contains much new and important matter, dealing, as the title-page indicates, with the ``evolutional order of the stars and the interpretation of their spectra.'' ''
\end{quoting}

It makes us want to have the book in our hands. 

\subsection{Evolution with time}

\begin{figure}[t]
  \includegraphics[width=0.6\textwidth]{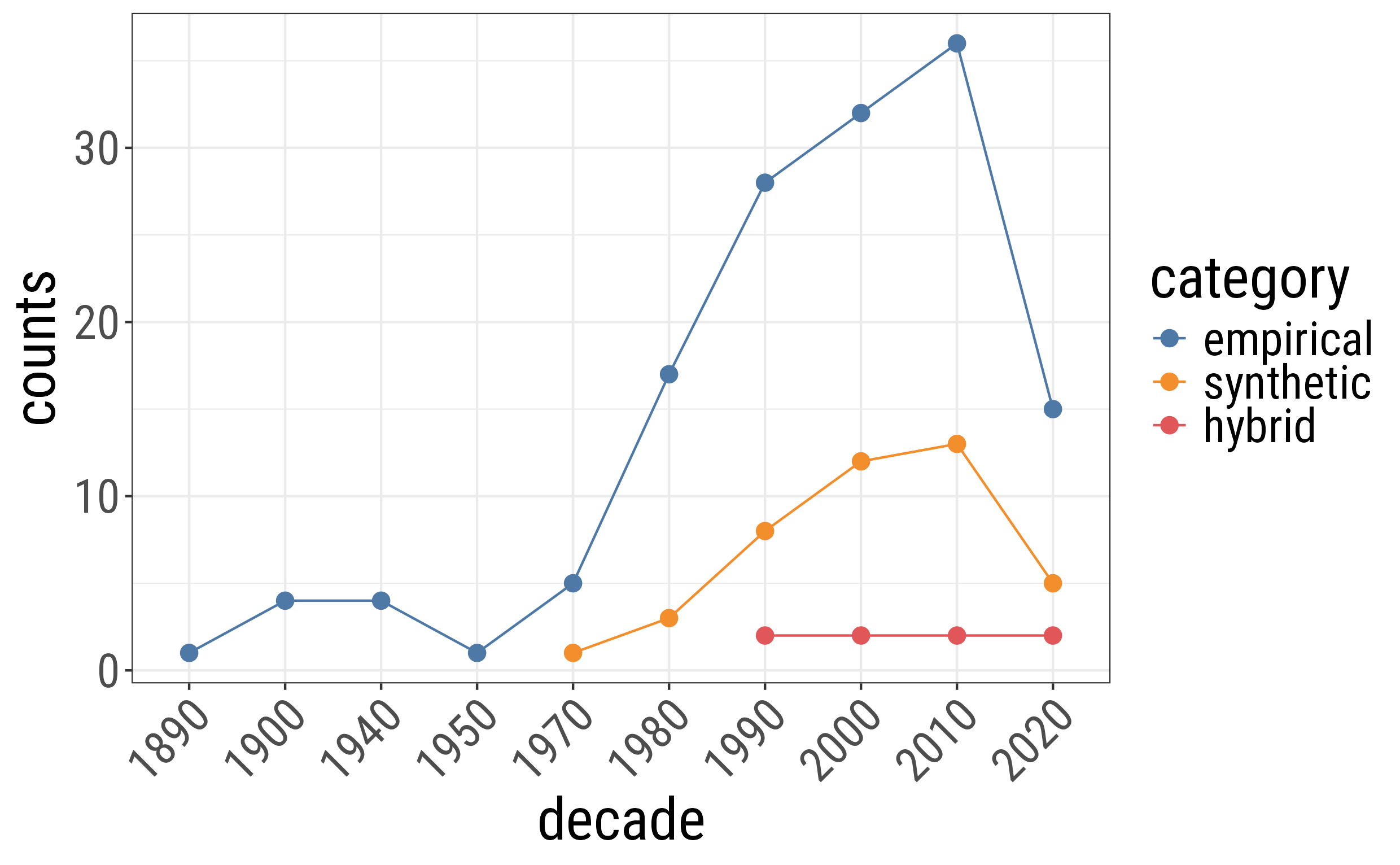}
  \caption{Number of papers presenting SSLs per decade. Colours identify the categories.}
  \label{fig-slide9}
\end{figure}

The number of SSL publications changed from a few per decade in its beginnings to about 50 in the last decade, as illustrated in figure \ref{fig-slide9}. The reason for the sharp rise in the seventies and eighties is unknown, but we can speculate. 

From an observational perspective, Charge-Coupled Devices (CCDs) began being used in astronomy in the mid-1970s, and they changed how astronomy is made. From theoretical grounds, Beatrice Tinsley publishes her work on evolutionary synthesis, opening the possibility of modelling the light of galaxies from observations of the Milky Way stars \citep[][thanks to Claus Leitherer for pointing it out]{tinsley68, tinsley74, tinsley_gunn76, tinsley78, tinsley79}.

It is also in the 70's that the first references with well-defined spectral resolution and wavelength coverage appear. They correspond to an atlas of stellar spectra by H. L. Johnson, observed with a spectrophotometer with silicon photodiodes \citep{johnson77}, and the seminal work by R. Kurucz on model atmospheres for G, F, A, B, and O stars \citep{kurucz79}.

From there on, the evolution in resolving power and wavelength coverage has been impressive, as seen in figure \ref{fig-slide10}. We now cover the Extreme UV with even a fraction of the X-Rays \citep{rauch03, craig+97} to the far-IV \citep{ardila+10, basel3}.

\subsection{Beatriz Barbuy's contribution}

\begin{figure}[t]
  \includegraphics[width=\textwidth, trim=0 0 0 38, clip]{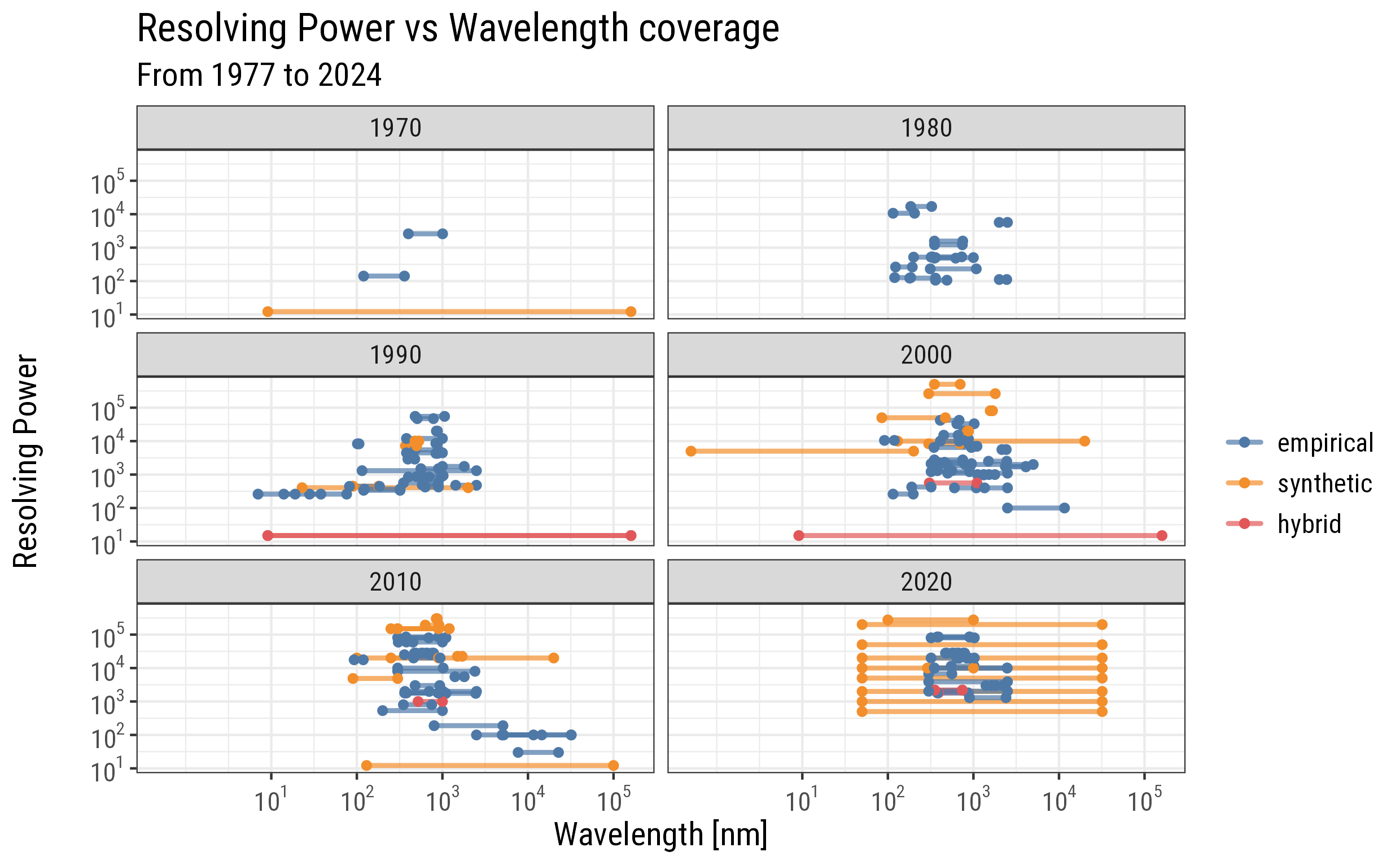}
  \caption{The coverage of SSLs in the space Resolving Power (R) \emph{vs} Wavelength from 1977 to 2024, per decade. The colours identify the SSL category.}
  \label{fig-slide10}
\end{figure}

Several stories can be told from the evolution shown in figure \ref{fig-slide10}, and I will highlight the contributions of Beatriz Barbuy. She advocated for the use of synthetic spectra to go beyond the chemistry of the solar neighbourhood.

In the nineties, from the observational context, \citet{peletier89, worthey+92} highlighted a significant limitation of empirical libraries: their inability to represent integrated light of elliptical galaxies. From model studies, \citet{barbuy+92} 
used the radiative transfer code PFANT \citep{barbuy82, cayrel+91} to investigate the behaviour of magnesium indices as a function of stellar parameters. \citet{barbuy94} then uses these models to compute integrated spectra of globular clusters in the range $\lambda\lambda$490 -- 540\,nm.

These model efforts converged in the 2000s. \citet{barbuy+03} presented a synthetic SSL designed to study the impact of $\alpha-$enhancement on $\lambda\lambda$460 -- 560\,nm.  The grid evolved to \citet{coelho+05}, a library of high-resolution synthetic spectra covering 
$\lambda\lambda$\,300\,nm to 1.8\,$\mu$m and both solar and $\alpha-$enhanced compositions.
This SSL made possible the development of the first simple stellar population models at high spectral resolution considering $\alpha$-enhancement in both stellar spectra and isochrones \citep{coelho+07}.

\section{The Present}

What is the state-of-the-art of SSLs in astronomy today? It is not a straightforward answer, but acknowledging the risk of missing relevant work, we can select a few publications as proxies for what the community offers.

\subsection{Empirical libraries}

Regarding a general-purpose empirical SSL for stellar populations, the X-Shooter Library is possibly the best that the community has to offer today \citep{chen+14, xsl-dr2, xsldr3}. It presents 830 spectra of 683 stars of all spectral types (see figures 1 and 2 in \citealt{xsldr3}), covering from the near UV to the near-infrared $\lambda\lambda$350-2480\,nm, at a resolving power of R $\sim$ 10\,000.

The X-Shooter spectrograph is indeed an impressive instrument \citep{XShooter}. With the XShootU effort, X-Shooter is being used to observe massive stars at low metallicity in the Magellanic Clouds \citep{sana+24}. XShootU is exploring a parameter space that is much needed and, so far, lacking in empirical libraries.
 
Going towards higher spectral resolution, the recalibrated UVES-POP \citep{borisov+23} provides observations of 406 stars in the whole optical range $\lambda\lambda$320 -- 1025\,nm, at impressive R $\sim$ 20\,000 and 80\,000 (!). 
A northern-hemisphere counterpart is presented in \citet{MELCHIORS24}, observed with the HERMES spectrograph. Empirical SSLs with ample coverage of the parameter space and R $\gtrsim$ 80k are gold for modellers such as me, who need high-quality benchmarks.

All libraries mentioned above are still ``classic'' in the sense that they have a few hundred stars. But with current and near-future surveys, we are assembling  10$^{5-6}$ observed stellar spectra \citep[e.g.][]{wang-lamost+22, sdss-dr18, cooper+23-desi}. How can we make sense of the large number of stellar spectra available now? Are we still going to publish SSLs on a star-by-star basis?

A few works attempt a different approach. \citet{wei+14, kesseli+17, zwitter+18} provide libraries with averaged stellar spectra grouped in different manners. By exploiting large amounts of individual stellar spectra, these approaches can provide empirical stellar spectra that are virtually noise-free, a feature that has only been available to synthetic libraries so far. These libraries allow for studies of dynamics \emph{within} stellar clusters \citep[e.g.][]{zwitter+18} and are a robust observational benchmark for evaluating and refining synthetic SSLs.

\subsection{Synthetic libraries}

Possibly the most comprehensive synthetic SSL available today is the updated BOSZ library \citep{meszaros+24}. They provide 628k spectra from 50\,nm to 32\,$\mu$m, eight different resolutions from R = 500 to 50\,000, 
metallicities [M/H] from --2.5 to 0.75 dex, 
[$\alpha$/M] from --0.25 to 0.5 dex,
[C/M] from --0.75 to 0.5 dex. The synthetic spectra were computed based on MARCS \citep{MARCS08} and ATLAS9 \citep{ATLASODFNEW, atlas9} model atmospheres and thus are suitable to study cool and warm stars (effective temperatures from 2\,800 to 16\,000\,K). 

The parameter space of the hot stars is covered by, e.g., \citet{zsargo+20}. The authors use CFMGEN code \citep{CMFGEN98} to compute spectra for OB main-sequence and Wolf-Rayet stars. About 80k models are available in the grid, covering three wavelength regions: 
UV (90--200\,nm), optical (350 -- 700\,nm) and NIR (1 -- 4\,$\mu$m).

For those interested in synthetic SSLs, it is useful to bookmark the curated listing of synthetic SSLs maintained by the \href{http://svo2.cab.inta-csic.es/theory/newov2/index.php}{Spanish VO} \citep{SVO06} and the \href{https://pollux.oreme.org}{POLLUX} database \citep{palacios+10}.

\subsection{Empirical vs theoretical libraries}

Ultimately, it is a matter of choice whether to adopt an empirical \emph{versus} a synthetic SSL in integrated light models. There are ways of combining both categories in a single library. The BaSeL libraries are possibly the most known case \citep{basel1, basel2, basel3}, 
but other options are available in literature \citep[e.g.][]{stritzinger+05, mironov+14, sMILES21}.
Yet, for the sake of the argument, I will keep empirical and synthetic SSLs apart in the remaining discussion.

On the one hand, empirical SSLs are better because the stars are real (even in the presence of uncertainties regarding the atmospheric parameters). The community has traditionally preferred empirical SSLs to model the integrated light of intermediate and old ages, given the limitations of line opacities in synthetic SSLs \cite[see, e.g.][]{coelho14}.
Conversely, synthetic SSLs are better because they cover the Kiel diagram more fully. Therefore, they have been largely used to model young ages, where a good parameter coverage of massive stars is required and not achievable by current empirical SSLs. This impasse between the two categories of SSLs is discussed at length in \citet{cbc20}.

Which of the two categories, empirical or synthetic, had the most impact?
We can use the number of citations as a proxy for impact. 
As of writing this manuscript, the total number of citations of the 211 articles gathered in section \ref{sec-past} is 33\,780. 
The three most cited papers account for 23\% of the total number of citations (7\,526), and they are all synthetic SSLs: 
 \cite{kurucz79} with 3\,860 citations,
 \cite{MARCS08} with 2\,278 citations, and 
 \cite{husser+13} with 1\,388.
I will then make the provocative statement that synthetic SSLs had more impact on astronomy.
 
In the fourth position, and the first empirical representative, comes MILES \citep{MILES1} with 1\,316 citations, having recently superseded the famous library 
by \citet{pickles98}, which comes in fifth with 1\,301 citations.
 
But are the current synthetic SSLs good enough to model the integrated light of old populations, despite known problems with opacities? I argue that, yes, they are. 

 \citet{moura+19} presents the code SynSSP, which uses synthetic stellar spectra to model the integrated light of globular clusters. \citet{renno+20} used the code to infer integrated abundances of Mg, Al, Si, Ca, Ti, Ba, and Eu in the integrated spectrum of 47Tuc. The results are compatible with the values derived from stellar resolved spectroscopy, which is an impressive feat for integrated light studies. In a similar manner but with different codes and isochrones, the work by \citet{larsen+22} uses synthetic stellar spectra to derive integrated abundances in extragalactic globular clusters (the abundances of the following elements have been derived: Mg, Si, Ca, Ti, Na, Sc, Cr, Mn, Ni, Cu, Zn, Zr, Ba, and Eu).
 
The performance of stellar population models based on empirical versus synthetic SSL has been accessed by Asa'd et al. (ApJ, in press). The authors infer integrated ages and iron abundance from a sample of Galactic globular clusters using spectral fitting. Stellar population models using empirical and synthetic SSLs have been employed, and the results compared to ages derived from isochrone fitting to CMDs and iron abundances from resolved stellar spectroscopy.
The authors conclude that, on average, models based on synthetic SSL match the isochrone ages better than models based on an empirical SSL ($\Delta$t = --1.9 \emph{vs} --4.0 Gyr). The same applies to iron abundance when compared to values derived from resolved stellar spectroscopy ($\Delta$[Fe/H] = +0.05 \emph{vs} +0.20 dex)

\section{The Future: what is ahead?}

I don't claim to be able to predict the future, but we can make some educated guesses.

\subsection{Empirical SSLs}

With current instrument facilities, the detailed spectroscopic observations of stars are limited to the Milky Way and its nearest neighbours. But the near-future will provide us with
resolved stellar spectroscopy beyond the Local Group.

An example is MOSAIC \citep{evans+16, MOSAIC}, a
multi-object and multi-integral field spectrograph with large FoV expected to see first light in 2035. It will provide spectra in the range $\lambda\lambda$ 0.47 -- 1.8 $\mu$m at R $\sim$ 5\,000 -- 20\,000.
Within the Local Group, MOSAIC will reach stars below the main sequence turn-off.
Observations of red giant stars will be possible well beyond the Local Group, including galaxies in the Sculptor group (NGC\,55, NGC\,300).
Tracers of young stellar populations (red and blue supergiants and super star clusters), will be observable at far greater distances, potentially out to 100 Mpc and beyond.

\subsection{Synthetic SSLs}
Regarding synthetic SSLs, we needed in the past, need in the present, and will need in the future updates in the model atmospheres physics and atomic and molecular opacities. It is a never-ending story.

Sophisticated modelling, such as radiative hydrodynamical simulations, has been a reality for hot stars for some time \citep[e.g.][]{leitherer+89, hillier90, santolayarey+97}.
However, for cool and warm stars, these models are still computationally challenging. Worth mentioning is the STAGGER-grid \citep{chiavassa+18}, which provides temporally averaged spectra based on 3D hydrodynamical simulations of stars with effective temperature from about 4\,000 to 7\,000\,K. The parameter coverage is not enough for stellar population models, yet it is the way to move forward.

In any case, the most sophisticated 3D magneto-hydrodynamical non-LTE radiative model will still be wrong if the opacities are wrong. We are measuring abundances in stars across the Galaxy, yet we have a limited understanding of the building blocks of these studies: atomic and molecular opacities.

We can work towards better opacities by empirically-motivated methods, often called astrophysical oscillator strengths \citep[e.g.][]{melendez_barbuy09, alicce, cai+24}. Yet, it is unavoidable to work on the fundamentals, such as laboratory data and quantum models focusing on the atomic and molecular transitions \citep[see, e.g. the report in][]{barklem+24}. A consistent effort towards the goal of better opacities is made by the ASOS Colloquium Series (\emph{International Colloquium on Atomic Spectra and Oscillator Strengths for Astrophysical and Laboratory Plasmas}; \citealt{asos13th}).

\subsection{How to deal with Big Data?}

The volume of observed and simulated data has grown so much that it prompts us to reevaluate how to make the SSLs available to the community. 

An interesting example is \citet{rubio+23}. The authors present “BeAtlas”: a model grid for B-type fast-rotating stars with circumstellar disks. It contains two grids of models: a purely photospheric (i.e. disc-less) grid, and a star plus disc grid (‘disc grid’). In total, 616\,000 synthetic spectra were computed under 3D NLTE radiative transfer. Instead of providing the flux predictions `as is', as commonly adopted, the authors provide spectra, photometry and images tailored to chosen observables or instruments. The available predictions cover from 100\,nm to the radio 4\,GHz. To help make sense of the massive amount of information, the publication accompanies a framework for Bayesian inference of the atmospheric and disk parameters. Rather than providing ``only'' the simulated data, the authors took a step forward and provided a comprehensive framework to study Be Stars. 

\section{Concluding remarks}

We came a long way. For a full listing of the references gathered in preparation for this review, please go to \url{https://scixplorer.org/public-libraries/-4DbD7e6Tw2WRz__tOPYIw}.

It is my opinion that SSLs will continue to dominate the impact on this field because of their larger predictive power, i.e. the ability to cover stellar atmospheric properties beyond the reach of our instrumental facilities. Also, as pointed out by Alvio Renzini in the closing session of the conference, the models are unavoidable because they are needed to derive the atmospheric parameters of observed stellar spectra. Yet,
empirical SSLs will always be the ``grounding truths'' that anchor the model SSLs.

I also believe we will have to reevaluate how to make the future SSLs available to the community, given the large volume and complex data that both observations and models reached. I do not know yet how best to do that.

Finally, if you like SSLs check the contributions by 
Abel de Burgos,
Lucimara Martins,
Morgan Camargo,
Thayse Pacheco and
Vinicius Branco
in this volume.

\vspace{0.5cm}
\noindent\textbf{Aknowledgments: } I would like to thank David Montes for sharing his compilation of SSLs and Letícia Laurindo for the help tabulating the information of the articles in the systematic review. The abstract of this manuscript was written with the help of \href{https://claude.ai/}{Claude.ai}.

\end{document}